\documentclass[11pt]{article}
\usepackage[latin1]{inputenc}
\usepackage[english]{babel}
\usepackage[namelimits]{amsmath}
\usepackage{authblk}
\usepackage{amssymb}
\usepackage{amsmath}
\usepackage{amsthm}
\usepackage{graphicx}

{\tiny}

\begin{document}
\title{{\bf } The fate for the interior content of a Black Hole from one-quarter entropy area-law}
\author[1,2,3]{S. Viaggiu\thanks{s.viaggiu@unimarconi.it}}
\affil[1]{Dipartimento di Scienze Ingegneristiche, Universit\'a degli Studi Guglielmo Marconi, Via Plinio 44, I-00193 Roma, Italy.}
\affil[2]{INFN, Sezione di Roma 3, I-00146 Rome Italy.}
\affil[3]{Dipartimento di Matematica, Universit\`a di Roma ``Tor Vergata'', Via della Ricerca Scientifica, 1, I-00133 Roma, Italy.}
\date{\today}\maketitle

\begin{abstract} 
In this paper we continue investigations concerning the physical nature of the black hole entropy. In particular, in order to depict massless excitations (gravitons)
leading to the one-quarter entropy area law,
we use a mechanical statistical approach. As a first result, we obtain that, starting with a radiation field, we cannot exactly obtain the one-quarter factor in 
entropy area law. In the aforementioned framework, the correct black hole entropy is obtained only in the case where the internal temperature $T_i$, proportional to the Bekenstein-Hawking one, is such  that $T_i\rightarrow 0$. As a consequence, according to other similar proposals in the literature, only a kind of Bose Einstein condensate (BEC) can exactly support the black hole entropy.    
\end{abstract}

Keywords; Black Holes, Entropy, Bose-Einstein condensate, Gravitons.
PACS Number(s): 05.20.-y,04.70.-s,04.60.-m,03.75.Nt

\section{Introduction}

Black holes are perhaps the most interesting and fashinating objects of the universe. In particular,
the Hawking discovery \cite{1} that black holes emit a termal radiation with a non vanishing entropy
$S_{BH}$ \cite{1,2} given by $S_{BH}=K_B A_h/L_P^2$, with $K_B$ the Boltzmann constant, $L_P$ the Planck length and $A_h$ the area of the event horizon, opened the doors for a better understanding of black hole physics. Arguments leading to this discovery rely
to general relativity and quantum mechanics.
Consequently, black holes represent a natural arena to understand quantum effects in a strong gravitational field. However, many issues are still open.\\ 
First of all, 
a complete statistical description of the degree of freedom depicting the black hole entropy is still lacking (see for example \cite{3}-\cite{s2}). Despite many efforts, it is thus of physical interest to understood what kind of matter-energy could survive inside the event horizon of a black hole. Motivated by this line of research, in \cite{16}-\cite{19} we have outlined
a statistical description of the black hole entropy in terms of trapped gravitons representing a radiation field. A discrete spectrum for the so trapped gravitons is obtained and used to calculate thermodynamic quantities. The semi-classical expression for the black hole entropy is obtained with a temperature proportional to the usual Bekenstein-Hawking one and as a result a pressure term arises in the first law of thermodynamic. In this regard, in \cite{16} we shown that, after using the aforementioned trapped gravitons gas, we obtain the correct entropy of a Schwarzschild black hole with a value of the internal temperature which differs from the correct theoretical value with an error of approximatively $10\%$. As a further development, it is thus necessary to find the exact interior content in order to obtain the one-quarter entropy area-law with the correct value of the internal temperature $T_i$. In this paper we outline a response to this issue.\\
In section 2 we discuss preliminary considerations. In section 3 we dig in deeper the case of a radiation field with respect to the results in \cite{16}-\cite{19}. In section 4 we outline a solution to the aforementioned issue, while in section 5 we study the chemical potential of our solution. Finally, section 6 is devoted to conclusions and final remarks. 

\section{Some preliminary considerations} 

The line element for a Schwarzschild metric with coordinates $\{t,r,\theta,\phi\}$ is:
\begin{equation}
ds^2=-\left(1-\frac{2GM}{c^2 r}\right)c^2 dt^2+\frac{dr^2}{\left(1-\frac{2GM}{c^2 r}\right)}+
 r^2\left(d\theta^2+\sin^2(\theta)d\phi^2\right),
\label{1}
\end{equation}
where $M$ is the ADM mass of the spacetime, i.e. the total mass-energy of the spacetime. As well known,
metric (\ref{1}) depicts the exterior metric of a spherically symmetrical astrophysical object, provided that $R\geq 2GM/c^2$, where $R$ is the areal radius and $2GM/c^2$ the Schwarzschild radius.
For $R=2GM/c^2$, metric (\ref{1}) depicts a black hole. Moreover, metric (\ref{1}) is a vacuum solution $\forall r>0$, and as a result the energy-momentum tensor is vanishing also inside the 
event horizon $r\leq R$. We can also think to a black hole solution filled with some kind of matter field equipped with a non-vanishing energy momentum tensor $T_{\mu\nu}\neq 0$:
\begin{equation}
ds^2=-A^2(r) dt^2+\frac{dr^2}{\left(1-\frac{2GM(r)}{c^2 r}\right)}+
 r^2\left(d\theta^2+\sin^2(\theta)d\phi^2\right).
\label{1a}
\end{equation}
We can thus use metric (\ref{1a}) and impose the continuity of the first and second funtamental form at $r=R$ in order to smoothly join the metrics (\ref{1}) and (\ref{1a}) 
for $R>2GM/c^2$. However, it should be stressed that 
our main purpose in this paper is to outline a statistical description of the black hole entropy. To this purpose, we are not interested in solving an exact model in general relativity. 
In fact, in order to study  possible sources of the degree of freedom leading to the well known black hole entropy, we only use  
the geometrical constraints imposed by general relativity. 
Hence, we consider a ball of areal radius $R$ and we study what is the possible source in its interior in order to exactly mimic the black hole entropy.\\ 
However, as discussed at the beginning of the next section, if we consider as source gravitons, then thanks to covariance energy-momentum tensor of gravitons is vanishing. 
Consequently the vacuum metric (\ref{1}) is suitable in order to obtain a semiclassical model where geometry is classical and the spectrum of gravitons inside is obtained by means of semiclassical considerations.\\
To start with, as shown in \cite{1,2}, black holes are equipped with a non-vanishing entropy $S_{BH}$ given by
$S_{BH}=K_B A_h/L_P^2$. In the usual approach, by denoting with $U$ the "internal" energy of the black hole with $U=Mc^2$, the first law of thermodynamics can be written as 
$T_{BH}dS_{BH}=dU$, where $T_{BH}=\frac{c\hbar}{4\pi K_B R}$ is the Hawking temperature that is the temperature of the termal radiation emitted from the black hole. Note that 
the work term 
is absent in this formula.\\ 
The use of $M$ as internal energy of our gravitons system can be motivated by the fact that the ADM mass is nothing else but the total energy of the black hole, together with the gravitational negative binding energy and the internal energy is the total energy of the gravitons system. Also note that for a black hole, thanks to the event horizon, for the Komar integral $E(r)$ calculated for any spacelike surface $\Sigma$ with $r>R $ we have $E(r)=M$. Conversely, for an ordinary star without event horizon, the mass calculated at $r=R$ by integrating the density $\rho$ over a proper volume is the proper mass $M_p$ (the one measured by a test mass near the surface $R$), with 
$M_p-M>0$. The reasonings above motivate the use of ADM mass $M$ as the internal energy of the black hole.\\
As argumented in \cite{16}, the lack of a work term in the first law for a black hole is due to the fact that an external observer measures only an Hawking flux of radiation at spatial infinity at the temperature $T_{BH}$ and consequently he is unaware of the degrees of freedom inside the 
black hole and hidden by the event horizon. An important question to be addressed is thus
where are stored the degrees of freedom leading to the Bekenstein-Hawking entropy.\\
To this purpose, in \cite{16} we suggested that the interior of a black hole is filled with a radiation 
field composed of massless excitations (gravitons) with equation of state $PV=U/3$, where $P$
is the internal pressure of the radiation field, $V=4\pi/3 R^3$ and 
$U=Mc^2=\frac{c^4 R}{2G}$ (see next section for more details).\\ 
Concerning the expression for the volume $V$, as well known this is not a simple task since in general relativity there is not a unique way to define volumes. The reader can, for example, see the references \cite{r1,r2,r3}. In any case in this paper, according to \cite{r4}, we quote for $V$ the "flat "expression $V=4\pi/3 R^3$. The aforementioned flat volume is 
called thermodynamic volume in \cite{r5}. As a further consideration motivating our choice, note 
that in a static spherical context, for a star with radial radius $R$ and energy density
$\rho$, we have for the ADM mass that $M=\int_{0}^{R}\rho dV, dV=4\pi r^2 dr$, thus with $dV$
the flat expression.\\
With our choices, the first law becomes:
\begin{equation}
T_i dS_{BH}=dU+PdV,
\label{2}
\end{equation}
where $T_i$ is the internal temperature of the radiation gas composed with massless excitations.
It is easy to see that $PV=U/3$, $U=Mc^2=\frac{c^4 R}{2G}$ and $S_{BH}=K_B A_h/L_P^2$ 
in (\ref{2}) do imply
that $T_i=2T_{BH}$. As a consequence, a work term appears for the radiation gas.\\
In fact, as shown in \cite{16} and discussed in the next section, for a radiation field we must take 
the internal temperature $T_i$ as $T_i=2T_{BH}$. Conversely, when the aforementioned value for $T_i$ is substituted in (\ref{2}) together with $U=Mc^2=\frac{c^4 R}{2G}$,
$S_{BH}=K_B A_h/L_P^2$ and $V=4\pi/3 R^3$,
we obtain the relation $PV=U/3$ suitable for a radiation field. Unfortunately, as shown in the next section, a radiation field with $T_i=2T_{BH}$ cannot exactly depict the $1/4$ term in $S_{BH}$.
We have thus need to test more general equations of state. To this purpose, let us consider the relation
\begin{equation}
T_i=\alpha T_{BH},\;\;\alpha\in{\Re}^+.
\label{4}
\end{equation} 
With a simple algebra, after substituing the (\ref{4}) in (\ref{2}) with again 
$U=Mc^2=\frac{c^4 R}{2G}$,
$S_{BH}=K_B A_h/L_P^2$ and $V=4\pi/3 R^3$, we get
\begin{equation}
PV=(\alpha-1)\frac{U}{3},\;\;\alpha\in{\Re}^+.
\label{3}
\end{equation}
The goal of the present paper is to show whether there is a non-negative value for
$\alpha$ allowing a statistical description of black hole entropy law with the correct $1/4$
factor. The mission is accomplished in section 4.\\
Note that the formula (\ref{4}) does imply that, also by introducing a work term, temperature is fixed in 
terms of geometrical quantities characterizing the black hole.\\
The usual pressureless first law expression is obtained with $\alpha=1$. Note that for 
$\alpha=0$, i.e. $T_i=0$ we have $PV=-\frac{U}{3}$. Hence, by relation $c^2\rho=U/V$ we 
have, in the case $\alpha=0$, that $\rho+3P$=0. In general relativity an equation of state 
such that $c^2\rho+3P=0$ it is  said to have zero active gravitational mass. Fluids with 
$c^2\rho+3P<0$ violate the strong energy conditions and gravity becomes repulsive (dark energy).
Fluids violating strong energy condition are obtained in our framework with $\alpha<0$ thus 
implying $T_i<0$.\\
In this section we have thus presented the first law (\ref{2}) that according to the usual thermodynamic approach for black holes is expressed only in terms of geometrical quantities, i.e. 
$R$ or $M$. In fact, also the pressure term $P$, thanks to (\ref{3}) is in turn a function of $R$ only. As well known, in ordinary thermodynamics, for a spherical objects of areal radius $R$ temperature is not fixed, while in a black hole context, because of the entropy-area law,
temperature is fixed in terms of $R$.\\
In the next sections we study a possible formulation of statistical mechanics leading to 
(\ref{2})-(\ref{3}), where obviously the geometrical constraints due to general relativity are taken into account. 

\section{Black Hole entropy: the case of a radiation field}

In \cite{16} we supposed a radiation field composed by gravitons trapped inside a spherical box with 
a discrete spectrum. Since we have  not at our diposal a widely accepted quantum theory of gravity, 
we must adopt an heuristic approach. As pointed in \cite{19a}, the study of electromagnetic waves have played an important role in order to quantize the free electromagnetic field. In the same manner, we may think that informations for the spectrum of gravitons trapped inside the event horizon of a black hole can be outlined by considering  gravitational waves trapped in a spherical cavity (stationary gravitational waves). To this regard, we can at first look consider a linearized gravitational wave traveling in the vacuum depicted in terms of 
Regge-Wheeler function \cite{19b}(axial perturbations, i.e. pure gravitational perturbations)
$Z^{(a)}_{\ell m}$ with equation:
\begin{equation}
-Z^{(a)}_{\ell m ,r,r}+\frac{\ell(\ell+1)}{r^2}Z^{(a)}_{\ell m}=\frac{\omega^2}{c^2}Z^{(a)}_{\ell m},
\label{z1}
\end{equation}
where $\ell, m$ denote Legendre indexes and $\omega$ is the angular frequency. 
As noticed in \cite{16}, we have a perfect analogy between the (\ref{z1}) and the 
radial part of the Schrodinger equation 
for a non-interacting particle, provided that for the impulse {\bf $Q$} we have {\bf $|Q|$}$=\frac{\hbar\omega}{c}$.
Consequently, following this analogy a graviton of angular frequency $\omega$ is 
equipped with energy 
$E=\hbar\omega=c|Q|$.\\
The solution of (\ref{z1}) can be expressed in terms of regular Bessel functions $J_{l}(r)$.
Hence, after imposing that gravitational waves are trapped, i.e. Dirichlet boundary conditions
with $Z^{(a)}_{\ell m}(R, \omega)=0$, 
the resulting spectrum  ${\omega}_{\ell n}$ is given by the following well motivated approximation:
\begin{equation}
{\omega}_{n \ell}\simeq\frac{c}{2R}\left(2+\ell+2n\right)\pi,\,\;\ell\geq 2,\;\;n\in\mathbb{N}.
\label{5}
\end{equation}
In this way, we have obtained an interior made of massless trapped gravitons. Since gravitons are 'pure tones'  of the gravitational field, thanks to covariance we may think that the associated energy-momentum tensor
is vanishing. Consequently, we have outlined an heuristic but physically motivated model where spacetime is classical and depicted by the vacuum metric (\ref{1}), but modes inside the event horizon are represented by a gas made of gravitons with the discrete spectrum (\ref{5}). Obviously, we stress that our aim is not to outline a procedure to quantize gravity but rather to obtain a naive but physically reasonable  way to justify the possible discrete spectrum of trapped gravitons inside the event horizon. The spectrum (\ref{5}) is our starting point in order to build a statistical mechanics framework for black holes.\\
To start with, the partition function for a radiation field so obtained is given by 
$Z_T=Z_r^N$ with:
\begin{equation}
Z_r=\frac{e^{-\left(\frac{2\pi c\beta\hbar}{R}\right)}}
{\left[1-e^{-\left(\frac{\pi c\beta\hbar}{2R}\right)}\right]
\left[1-e^{-\left(\frac{\pi c\beta\hbar}{R}\right)}\right]},
\label{6}
\end{equation}
where $\beta=1/(K_B T)$. We can calculate energy $U_r$ by $-N{\left(\ln Z_r\right)}_{,\beta}$:
\begin{equation}
U_r=\frac{2\pi Nc\hbar}{R}+
\frac{c\pi N\hbar}{2R\left[e^{\left(\frac{\pi c\beta\hbar}{2R}\right)}-1\right]}+
\frac{c\pi N\hbar}{R\left[e^{\left(\frac{\pi c\beta\hbar}{R}\right)}-1\right]}.
\label{7}
\end{equation}
Note that the term $\frac{2\pi Nc\hbar}{R}$ in (\ref{7}) is independent on $T$ and does not contribute to the entropy. In fact for the free energy 
$F$ we have, by definition, $F=-NK_B T\ln(Z_r)$ with 
$\frac{\partial F_r}{\partial T}=-S$. Hence the term $\frac{2\pi Nc\hbar}{R}$ in (\ref{7})
represents the zero point energy and can thus be subtracted from expression (\ref{7}).
In section 5 we show that the inclusion of zero point energy leads to a bizarre expression for the 
chemical potential thus physically justifying this subtraction. 
Entropy can be defined in the usual way:
\begin{equation}
S=-K_B\sum_{\ell=2}^{\infty}\sum_{n=0}^{\infty} P_{n\ell}\ln\left(P_{n\ell}\right),\;\;
P_{n\ell}=\frac{e^{-\beta E_{n\ell}}}{Z_T},
\label{rr1}
\end{equation}
where $E_{n\ell}=\hbar{\omega}_{n\ell}$ and ${\omega}_{n\ell}$ given by (\ref{5}).\\
It is easy to see that:
\begin{equation}
TS=NK_B T\ln\left(Z_r\right)+U
\label{rr2}
\end{equation}
After adopting the usual relation $F=U-TS$, we obtain $F=-K_B T\ln\left(Z_T\right)$. 
We thus  
have $\frac{\partial F}{\partial T}=-S$ and $\frac{\partial F}{\partial V}=-P$. 
Consequently for the entropy we obtain:
\begin{equation}
S=-NK_B\left[\ln\left(1-e^{-\frac{X}{2}}\right)+
\ln\left(1-e^{-X}\right)\right]+
\frac{c\pi\hbar N}{2TR}\frac{\left(3+e^{\frac{X}{2}}\right)}{\left(e^X-1\right)},\;\;
X=\frac{c\pi\beta\hbar}{R},
\label{E2}
\end{equation}
while for the pressure we have:
\begin{equation}
P=\frac{c\pi N\hbar\left[e^{-\frac{X}{2}}+3e^{-X}\right]}{2R^2\left(1-e^{-X}\right)}
\frac{dR}{dV},\;\;V=\frac{4\pi}{3} R^3.
\label{rr3}
\end{equation}
After comparing equations (\ref{rr3}) and (\ref{7}) (without 
obviously, as stated above, the term $\frac{2\pi Nc\hbar}{R}$)
we have 
\begin{equation}
PV=U_r/3, 
\label{z2}
\end{equation}
i.e. a radiation field. This means that the spectrum (\ref{5}) leads to a graviton system looking 
like a radiation field. It is also interesting to note that in the limit
$\hbar\rightarrow 0$ we have again the equation of state (\ref{z2}), but with 
$U=2NK_B T$. In practice, we have in the classical limit a classical gas with  the 
equipartion energy law fulfilled with $4N$ degrees of freedom. In this regard our gas is not working classicaly as an ideal classical gas of $N$ particles where $U=3/2 NK_B T$. This feature for the classical limit of our gas is a consequence of (\ref{7}) and in turns of the particular
graviton spectrum (\ref{5}).\\
A further important relation can be outlined by imposing the general relativistic expression 
$U_r=Mc^2=\frac{c^4 R}{2G}$: from (\ref{7}) we obtain:
\begin{equation}
N=\frac{R^2}{\pi L_P^2}
\frac{1}{\frac{1}{\left[e^{\frac{2\pi^2}{\alpha}}-1\right]}+
\frac{2}{\left[e^{\frac{4\pi^2}{\alpha}}-1\right]}}.
\label{rr4}
\end{equation}
As a result of such assumptions and after putting the (\ref{rr4}) into (\ref{E2}), we
obtain the final form of the black hole entropy given by:
\begin{eqnarray}
& & S_{BH}=K_B Y(\alpha)\frac{A_h}{4L_P^2},\;\;A_h=4\pi R^2,\nonumber\\
& & Y(\alpha)=\frac{b}{\alpha\pi^2\left(3+e^{\frac{2\pi^2}{\alpha}}\right)}\label{8}\\
& & b=-\alpha e^{\frac{4\pi^2}{\alpha}}\ln\left(1-e^{-\frac{2\pi^2}{\alpha}}\right)-
\alpha e^{\frac{4\pi^2}{\alpha}}\ln\left(1-e^{-\frac{4\pi^2}{\alpha}}\right)+6\pi^2+\nonumber\\
& & +2\pi^2 e^{\frac{2\pi^2}{\alpha}}+\alpha \ln\left(1-e^{-\frac{2\pi^2}{\alpha}}\right)+
\alpha\ln\left(1-e^{-\frac{4\pi^2}{\alpha}}\right)\nonumber. 
\end{eqnarray}
It is easy to see that, in order to obtain the one-quarter area law, equation $Y(\alpha)=1$ in (\ref{8}) can be written as:
\begin{equation}
Y(\alpha)=\frac{2}{\alpha}+positive\;\;\; term.
\label{9}
\end{equation}
Since we have, as shown above, a radiation field, we must impose $\alpha=2$. From (\ref{9})
is evident that the value $Y(2)=1$ cannot be obtained. In \cite{16} it is argumented that a better approximation for a radiation field could give the correct result. To this purpose we can, as an example, explore the following more simple discrete spectrum:
\begin{equation}
{\omega}_n=\frac{ca\pi n}{R},\;\;\;a\in\Re^+.
\label{10}
\end{equation}
The spectrum (\ref{10}) is not obtained by using reasonings concerning gravitons and can be interpreted, thanks to linearity, to the one suitable to depict massless 
excitations as, for example, photons. In this regard, the interior of the confining
spherical box should be described by metric (\ref{1a}). However, as stated in section above, in order 
to mimick a black hole it is enough for our purposes that the ADM mass $M$ of the black hole is fixed to be the internal energy of the configuration.
By adopting the same procedure leading to (\ref{8}), with (\ref{10}) for the black hole  
entropy $S_{BH}$ we obtain:
\begin{eqnarray}
& & S_{BH}=K_B Y(\alpha)\frac{A_h}{4L_P^2},\;\;A_h=4\pi R^2,\label{11}\\,
& & Y(\alpha)=\frac{2}{\alpha}+
\frac{\left(1-e^{\frac{4a\pi^2}{\alpha}}\right)}{2a\pi^2}
\ln\left(1-e^{-\frac{4a\pi^2}{\alpha}}\right)\nonumber.
\end{eqnarray}
Also for (\ref{11}) we have that $Y(2)=1+positive\;\; term$.\\
More generally, we can use, instead of (\ref{5}), the spectrum: 
\begin{equation}
{\omega}_{\ell n}=\frac{Ac\pi}{2R}(2+\ell)+
\frac{Bc\pi n}{R},\,\;\ell\geq 2,\;\;n\in\mathbb{N},
\;\{A,B\}\in\Re^+.
\label{12}
\end{equation}
Spectrum (\ref{12}) can be also related to a gas of gravitons where the suitable
interior metric is the (\ref{1}). 
Once again, independently from $\{A,B\}\in\Re^+$, after subtracting, as for (\ref{8}), zero point energy we obtain $Y(\alpha)=\frac{2}{\alpha}+positive\;\;term$. As a consequence there is no way to obtain the one-quarter area law of a black hole.\\
The calculations above show that the radiation equation of state $PV=U/3$ is not suitable
to depict the interior of a black hole. In the next section we show how in our framework a solution 
leading to the area entropy-law suitable for a black hole can be obtained.\\
As a final consideration of this section, we study the extensivity of the thermodynamic relations.
As well known (see for example \cite{r6} and references therein), longe range forces as gravity pose
limitations to Boltzmann-Gibbs statistical mechanics. For this purpose, consider the internal energy
$U_r$ given by (\ref{7}). Although we are certainly in a strong gravitational regime, black hole 
physics is dictated by the constraints provided by general relativity. Hence, formula 
(\ref{7}) is the statistical expression of the internal energy as a consequence of the gravitons
spectrum (\ref{7}). However, general relativity requires that the internal energy of a black hole is 
its ADM mass $M$ with $U_r=\frac{c^4 R}{2G}$, leading to the important relation
(\ref{rr4}). As a consequence of these constraints we have $U_r=Mc^2$ and extensivity of internal energy follows from linearity in terms of $M$. It is interesting to note that extensivity can be 
also seen as a consequence of holography, without imposing directly the equality
$U_r=Mc^2$. In fact, after imposing the Bekenstein-Hawking
expression for $T$ in $U_r$ we have that $U_r\sim\frac{N}{R}$. Holography does imply that 
$N\sim A\sim R^2$ and consequently $U_r\sim R\sim M$. 

\section{BEC for the interior of a Black Hole}

According to the reasonings above we must explore more general equations of state than the 
(\ref{z2}). Therefore, in this section we study models with equation of state
\begin{equation} 
PV=\gamma U,\;\;\gamma\in\Re.
\label{z3}
\end{equation}
The equation of state  of section 3 is regained after setting $\gamma=\frac{1}{3}$, i.e. 
$\alpha=2$. What we need is to generalize the spectrum (\ref{5}), suitable for a radiation field, in such a way the general linear equation of state (\ref{z3}) is fulfilled. To this purpose, we introduce a scalar field $\Phi(R)$ such that, instead of (\ref{5}), 
we have ${\omega}={\omega}_{r}+\frac{\Phi(R)}{N}$, where 
${\omega}_{r}$ is given, for example, by (\ref{5}). 
Suppose thus to have a radiation field made of massless excitations with angular frequency ${\omega}_{r}$ and energy 
$E=\hbar{\omega}_r$. The following theorem 
\cite{18,19} holds:\\

{\bf Theorem}: {\it Let $\{\omega_r\}$ denote the spectrum of a radiation field with equation of state $PV=U_r/3$ composed of $N$
massless excitations enclosed in a spherical box of proper areal radius $R$ and volume $V$.
Then the ones with angular frequency ${\omega}={\omega}_{r}+\frac{\Phi(R)}{N}$ and given internal energy 
$U(R)=Mc^2$ 
have a linear equation of state $PV=\gamma U,\;\gamma\in\Re$ if and only if the differentiable funcion $\Phi(R)$ satisfies the following equation}:
\begin{equation}
\hbar\left[R\frac{d\Phi}{dR}+\Phi(R)\right]=U(R)(1-3\gamma),
\label{13} 
\end{equation}
{\it together with the condition}
\begin{equation}
U-\hbar\Phi(R)\geq 0.
\label{14}
\end{equation}
For a proof see \cite{18,19}. As a consequence, theorem above gives a necessary and sufficient
condition for $\Phi(R)$
in order to have a gas with the equation of state (\ref{z3}) or (\ref{3})
with $\alpha-1=3\gamma$.
Note that the angular frequency $\omega$ in the theorem above has exactly the same meaning of the one present in the spectrum (\ref{5}). 
As a consequence of (\ref{13}), the scalar field $\Phi(R)$ is capable to transform 
a radiation field 
with $PV=U_r/3$ into a system with a $\gamma$-linear equation of state. Note that with $\gamma=1/3$
($\alpha=2$)
we obtain the solution $\Phi(R)=k/R$ that can be included in (\ref{5}) and thus without loss of generality we can take $k=0$, i.e. radiation is encoded in the spectrum $\{\omega_r\}$.\\ 
Also note that we have $F=F_r+\hbar\Phi(R)$ and since 
$\frac{\partial F}{\partial T}=-S$ and $\Phi(R)$ does not depend explicitely on $T$
(and also on $N$), 
we have $\frac{\partial F}{\partial T}=\frac{\partial F_r}{\partial T}$.\\
To start with, in terms of $U_r$ and $\Phi(R)$ we have:
\begin{equation}
U=U_r+\hbar\Phi(R).
\label{15}
\end{equation} 
For our purposes, for $U_r$ we can adopt expression (\ref{7}) (without, once again, the "zero point
energy").
For a black hole obviously we necessarily must have $U=Mc^2=\frac{c^4 R}{2G}$. By putting the aforementioned expression for $U$ in (\ref{13}) we obtain for $\Phi(R)$ the solution 
\begin{equation}
\Phi(R)=\frac{c}{4L_P^2}R(1-3\gamma). 
\label{kg}
\end{equation}
After substituting the solution (\ref{kg}) for $\Phi(R)$ in (\ref{15})
we obtain:
\begin{equation}
U_r=\frac{c^4 R}{2G}\left(\frac{\alpha}{2}\right),
\label{16}
\end{equation} 
Concerning extensivity for the expression (\ref{15}) note that the same arguments outlined at the 
end of section 3 are still valid. Moreover, also note that for $\Phi(R)$ given by (\ref{kg})
we have $\Phi(R)\sim R\sim M$ and consequently this term is clearly extensive. Consequently, extensivity follows also for (\ref{15}), with the help of (\ref{kg}) and (\ref{16}).\\
Without loss of generality, for  explicit calculations we use for the spectrum expression (\ref{5}) related to a radiation field of gravitons. 
It is easy to see that with expressions (\ref{10}) and (\ref{12}) the same physical conclusions follow.
With $U_r$ given by (\ref{7}) (without, as stated above, the term $\frac{2\pi Nc\hbar}{R})$, equation (\ref{16}) becomes: 
\begin{equation}
N=\left(\frac{\alpha}{2}\right)\frac{R^2}{\pi L_P^2}
\frac{1}{\frac{1}{\left[e^{\frac{2\pi^2}{\alpha}}-1\right]}+
\frac{2}{\left[e^{\frac{4\pi^2}{\alpha}}-1\right]}}.
\label{17}
\end{equation}
In order to calculate entropy, we must calculate the partition function $Z_T=Z^N$ for $N$ massless 
excitations. We have:
\begin{equation}
Z=\sum_{\ell=2}^{\infty}\sum_{n=0}^{\infty} 
e^{-\left[\beta\hbar\left(\omega_{\ell n}+\frac{\Phi(R)}{N}\right)\right]}=
\frac{e^{-\left(\frac{2\pi c\beta\hbar}{R}\right)}e^{-\beta\hbar\frac{\Phi(R)}{N}}}
{\left[1-e^{-\left(\frac{\pi c\beta\hbar}{2R}\right)}\right]
\left[1-e^{-\left(\frac{\pi c\beta\hbar}{R}\right)}\right]},
\label{E1}
\end{equation}
where $\omega_{\ell n}$ is given by expression (\ref{5}). As usual, for the free
energy $F$ we have $F=-NK_BT\ln\left(Z\right)$. After applying the usual formula
$\frac{\partial F}{\partial T}=-S$ we obtain again for entropy $S$ 
expression (\ref{E2}).\\
Finally, with expression (\ref{17}) for $N$ and the (\ref{4}) for the temperature $T=T_i$, 
instead of (\ref{8}) we obtain for the black hole entropy 
$S_{BH}$ the expression:
\begin{equation}
S_{BH}=K_B \left(\frac{\alpha}{2}\right)Y(\alpha)\frac{A_h}{4L_P^2},\;\;A_h=4\pi R^2,
\label{18}
\end{equation}
with $Y(\alpha)$ given by (\ref{8}). As a consequence we have 
\begin{equation}
\left(\frac{\alpha}{2}\right)Y(\alpha)=1+
\left(\frac{\alpha}{2}\right)\left(positive\;\;term\right).
\label{19}
\end{equation}
From (\ref{19}) we deduce that the only way to obtain $\left(\frac{\alpha}{2}\right)Y(\alpha)=1$
is to perform the limit $\alpha\rightarrow 0$: performing this limit we have
\begin{equation}
S_{BH}=K_B\frac{A_h}{4L_P^2}\left(1+\frac{\alpha}{2}+o(\alpha)\right),\;\;
\alpha\rightarrow 0.
\label{20}
\end{equation}
and as a result the usual black hole entropy formula emerges in the limit
$\alpha\rightarrow 0$.
As stated above, the same result can be obtained by adopting as initial spectrum  the
(\ref{10}) and (\ref{12}). 
From a physical point of view, the limit $\alpha\rightarrow 0$ does imply 
$T_i\rightarrow 0$. This means that the one-quarter entropy area law can be obtained if and only if
the massless excitations inside are at zero absolute temperature. This is reminescent of 
BEC (see for example \cite{20} for a comprensive review), but with a non vanishing entropy 
at the zero absolute temperature. A BEC made of gravitons for the interior of a black hole has been proposed in 
\cite{21,22,23} where vertex structures  supposed inside a black hole lead  to graviton
condensate. The idea that the interior of a black hole looks like a large N system is due to
't Hooft \cite{24}. Our approach is inspired by the idea in \cite{24}. However, differently from
\cite{21,22,23}, our starting point is  the black hole entropy and the BEC condensate inside is a direct consequence of this assumption.\\
For a better physical understanding of our result, we must study the behavior of thermodynamic quantities in the limit $\alpha\rightarrow 0$. As stated above, in this limit the internal temperature $T_i\rightarrow 0$ and the entropy looks like expression (\ref{20}).
From (\ref{16}) we deduce that $\lim_{\alpha\rightarrow 0}U_r=0$.
Finally, from (\ref{17}) we can deduce the important relation between $N, R,\alpha$ in the limit
$\alpha\rightarrow 0$:
\begin{equation}
N\sim\frac{R^2}{\pi L_P^2}\left(\frac{\alpha}{2}\right) e^{\left(\frac{2\pi^2}{\alpha}\right)}.
\label{21}
\end{equation}
Expression (\ref{21}) does imply that, by keeping the areal radius $R$ finite, the number of massless excitations (gravitons) $N\rightarrow\infty$ in the limit $\alpha\rightarrow 0$ with the principal part given by (\ref{21}). 
A relation similar to (\ref{21}) has been conjectured in \cite{21,22,23}
and further justified in \cite{25}. Conversely, in our approach formula (\ref{21}) is a direct consequence of entropy area-law, i.e. a direct consequence of the one-quarter factor in the entropy formula of a black hole.\\
A further interesting consideration concerns the equation of state of this 'large' $N$ system. In fact,
for $\alpha=0$ we have $PV=-\frac{U}{3}$ and as a result the pressure is negative. In a general relativistic context, as stated at the end of section 2, it is equivalent to a fluid 
with zero active 
gravitational mass, while for $PV=\gamma U$ with $\gamma <-\frac{1}{3}$ we have systems with negative active gravitational mass (dark energy) and as a consequence gravity is repulsive. The fact that a BEC is obtained exactly with equation of state $PV=-\frac{U}{3}$ is interesting from the point of view of the stability of the BEC made of gravitons. This point can be matter for futures 
investigations. As a final consideration for this section, we mention the fact that with 
(\ref{10}) and (\ref{12}) physical considerations and results are the same of the ones obtained with
(\ref{5}) with the one-quarter entropy area law obtained only in the limit $\alpha\rightarrow 0$ and with formula (\ref{21}), for (\ref{10}) and (\ref{12}) respectively given by: 
\begin{eqnarray}
& & N\sim\frac{R^2}{\pi L_P^2}\left(\frac{\alpha}{2}\right) 
e^{\left(\frac{4a\pi^2}{\alpha}\right)}, \label{22}\\
& & N\sim A\frac{R^2}{\pi L_P^2}\left(\frac{\alpha}{2}\right) 
e^{\left(\frac{2A\pi^2}{\alpha}\right)}.\nonumber
\end{eqnarray}
For a better understanding of the limit for $\alpha\rightarrow 0$ we must analyse the chemical potential in that limit in the next section.

\section{Chemical potential}
For the calculation of the chemical potential $\mu$ we must to calculate the free energy $F$. For 
(\ref{5}) without 'zero' point energy, we have\footnote{Similar expressions hold with 
(\ref{10}) and (\ref{12}) with the same physical conclusions.}
\begin{equation}
\mu={\left(\frac{\partial F}{\partial N}\right)}_{V,T}=
\alpha\frac{c\hbar}{4\pi R}
\left[\ln\left(1-e^{\frac{-2\pi^2}{\alpha}}\right)+\ln\left(1-e^{\frac{-4\pi^2}{\alpha}}\right)\right].
\label{23}
\end{equation}
Expression (\ref{23}) clearly shows that the chemical potential is negative at any temperature, as happens for a boson gas. Moreover, in the limit $\alpha\rightarrow 0$ ($T_i\rightarrow 0$) we have that
$\mu\rightarrow 0$. As a consequence we have the usual behavior of chemical potential for bosons
with $\mu=0$ exactly at $T_i=0$ with $N\rightarrow\infty$ in this limit, according to the original idea in \cite{24} of a black hole as a 'large $N$ system'. Thus in our case chemical potential is  
exactly zero at $T_i=0$ where all excitations are in the ground BEC of usual boson gas, but  in our case entropy and internal energy $U$ (ADM mass) are not vanishing in the limit of zero internal temperature. This phenomenon is mainly due to the formula (\ref{21}) that in turn is due to the 
term $\Phi(R)$. The term $\Phi$ is explicitely independent on $T_i$ and $N$ and looks like a similar term arising in solid state physics. In fact, in solid physics state
a term depicting energies of all atoms in a solid in the equilibrium state where oscillations are zero is present. Another 
important ingredient in our model is that the internal energy $U$ is held fixed to the ADM mass
of the black hole, i.e. $U=Mc^2=\frac{c^4 R}{2G}$. It is this constraint that implies equation
(\ref{17}). This is a crucial difference with respect to an ordinary thermodynamic system, where
the volume of the box containing the gas generally does not fix the internal energy $U$. Conversely, for a black hole the internal energy is fixed by the areal radius of 
the event horizon.\\
As a final consideration, we analyse the consequences of the inclusion of the term $\frac{2\pi Nc\hbar}{R}$ in (\ref{7}). In this case, for chemical potential $\mu$, 
instead of (\ref{23}) we have:
\begin{equation}
\mu={\left(\frac{\partial F}{\partial N}\right)}_{V,T}=
\alpha\frac{c\hbar}{4\pi R}
\left[\frac{2\pi c\beta\hbar}{R}+\ln\left(1-e^{\frac{-2\pi^2}{\alpha}}\right)+\ln\left(1-e^{\frac{-4\pi^2}{\alpha}}\right)\right].
\label{24}
\end{equation}
The chemical potential defined in (\ref{24}) is negative up to a certain temperature 
$T_i=T_i^*$ with $\alpha\simeq 50$, while for $T_i<T_i^*$ we have $\mu>0$ with a monotonically decreasing behavior in term of $\alpha$ (i.e. $T_i$) and with 
$\mu(\alpha\rightarrow 0)=\frac{2\pi c\hbar}{R}$. Hence, differently from the usual boson case, chemical potential becomes positive at sufficiently low temperatures. 
We also note that  instead of 
(\ref{22}) we have $N\sim R^2\frac{\alpha}{2}$ and as a consequence in the limit
$\alpha\rightarrow 0$ we have $N\rightarrow 0$ with $S_{BH}\rightarrow 0$. In that case the one-quarter area law is obtained with $\alpha\simeq 50$, i.e. we obtain a fluid violating dominant energy condition (violation of causality). Also note that for such exotic situation, BEC could arise up to $T_i=T_i^*$. However, for $T_i<T_i^*$ chemical potential 
(\ref{24}) becomes positive and complete BEC cannot take place.\\
Summarizing, the inclusion of the term $\frac{2\pi Nc\hbar}{R}$ leads to a bizarre gas with a chemical potential suitable for fermions at low temperatures and for bosons above a certain temperature $T_i^*$ with an exotic equation of state violating dominant energy condition. Moreover, for $T_i\rightarrow 0$ we expect a degenerate Fermi gas, but in our case $N\rightarrow 0$ 
and $S_{BH}\rightarrow 0$ in that limit.\\
These facts physically justify the subtraction of the aforementioned term.

\section{Conclusions and final remarks}

In this paper we continued the investigations in \cite{16,17,19,19}. We solved an issue present in \cite{16,17}. In fact, in \cite{16,17} we started with a spectrum depicting radiation but this spectrum does not lead exactly to the one- quarter entropy area law. First of all, in this paper 
we demonstrated that also by taking a more general linear spectrum depicting a radiation 
field, the black hole entropy cannot be exactly obtained, but only within a certain error. In order to obtain the well known black hole entropy, we use the theorem shown in \cite{18,19}. With the help of  the aforementioned 
theorem we can depict statistical mechanics of a gas with a discrete spectrum and a linear equation of state depending on a real parameter $\alpha$. As an interesting fact, we obtain the black hole entropy if and only if $\alpha\rightarrow 0$, i.e. with a BEC at absolute zero. This result is in agreement with the proposals present in \cite{21,22,23,25}: there, a BEC for the interior of a black hole is supposed and studied. However,
our approach is different from the ones in \cite{21,22,23,25}. In fact, in our approach a BEC arises as a consequence of imposing the usual black hole entropy with the well known one-quarter factor. The only constraints we adopted are the expression of the black hole entropy and the internal energy $U$ as the ADM mass of the black hole.\\
It is also interesting to note that in our approach expressions (\ref{21}) and (\ref{22}) arises as a consequence of our setups, while a similar (but not identical!)
expression is conjectured in \cite{21,22,23} and further 
justified in \cite{25}.\\
Also note that from (\ref{20}) it follows that for $\alpha>0$ (i.e. $T_i>0$) the entropy is greater than the one of a black hole, with corrections vanishing for $\alpha\rightarrow 0$, i.e. 
$N\rightarrow\infty.$ Since a black hole entropy inside a spherical region of areal radius $R$ has the maximum allowed entropy, it follows that an object within such a region with a
greater entropy will be unstable (see for example \cite{26,27}) and will collapse into a black hole.
As a consequence, a black hole, in our approach,  
must be filled with a BEC of massless excitations (gravitons) at $T_i=0$.\\
We stress that our result is a direct consequence of the one-quarter factor in the entropy law for a black hole: it is the factor $1/4$ that strictly does imply $\alpha=0$.\\
It seems physically reasonable and interesting that the greatest entropy 
available in a spherical box is obtained
with the lowest achievable temperature.
Our result also confirms the magic of the factor $1/4$ in black hole entropy.

\end{document}